# Jet- and Wind-Driven Evolution of Galaxy Structure in Radio-Loud and Radio-Quiet Quasars: Implications for the $M_{\mathrm{BH}} - \sigma$ Relation

David Garofalo
Department of Physics, Kennesaw State University, USA

## Abstract

We present a unified framework for the evolution of massive elliptical galaxies that simultaneously accounts for the Sérsic index, stellar velocity dispersion, star formation rate, nuclear stellar density, and the diversity of evolutionary tracks in the $M_{\mathrm{BH}}$–$\sigma$ plane. In this picture, massive ellipticals originate from gas-rich mergers and subsequently evolve through active galactic nucleus phases whose properties are determined by black-hole spin and accretion-flow orientation. Counterrotating circumbinary disks efficiently extract angular momentum, reducing coupling to the stellar component during coalescence. These systems emerge as FRII high-excitation radio galaxies and subsequently evolve, as the black-hole spin passes through zero and into corotation, into long-lived FRI low-excitation radio galaxies. We argue that this prolonged FRI phase is the primary driver of the stellar properties of radio-loud ellipticals. Tilted FRI jets inject turbulence and bulk motions into the multiphase interstellar medium, producing dynamically hot stellar populations while suppressing central star formation. The combined effect increases stellar velocity dispersion, limits nuclear stellar density growth, and drives evolution toward high Sérsic indices. Consequently, radio-loud systems follow a two-stage evolutionary track in the $M_{\mathrm{BH}}$–$\sigma$ plane: rapid black-hole growth followed by increasing stellar velocity dispersion during the extended FRI phase. In contrast, systems born with corotating accretion evolve as radio-quiet quasars, where efficient disk-wind feedback couples black-hole growth and stellar velocity dispersion, producing an approximately diagonal evolutionary track. Within this framework, the observed scatter and apparent bifurcation of the $M_{\mathrm{BH}}$–$\sigma$ relation arise naturally from these two distinct evolutionary pathways.

## 1. Introduction

A self-consistent explanation for the structural and kinematic properties of massive elliptical galaxies remains elusive. Massive elliptical galaxies exhibit a range of correlated properties, including systematically varying Sérsic indices, large stellar velocity dispersions, low present-day star formation rates, and diverse nuclear stellar densities spanning cuspy to core-like profiles. While these properties show clear trends with galaxy mass and evolutionary history, they are often studied in isolation. A comprehensive model of galaxy evolution must instead account for their joint behavior within a single physical framework.

A major focus of previous work has been the $M_{BH} - \sigma$ relation, which links supermassive black hole mass to stellar velocity dispersion (e.g., Ferrarese & Merritt 2000; Gebhardt et al. 2000;

Kormendy & Ho 2013). This relation is commonly interpreted as evidence for co-evolution between black holes and their host galaxies, driven by feedback processes that regulate both accretion and star formation (Silk & Rees 1998; King 2003; Fabian 2012). However, while the $M_{\mathrm{BH}} - \sigma$ relation provides a useful diagnostic, it represents only a projection of a more complex set of galaxy properties and does not by itself explain the origin of global structure, star formation histories, or nuclear stellar profiles.

The structural properties of ellipticals are frequently described in terms of the Sérsic index $n$, which characterizes the radial distribution of stellar light (Sérsic 1968; Graham & Driver 2005). High Sérsic indices are typically associated with massive systems that have undergone significant dynamical evolution, often attributed to merger-driven processes and violent relaxation (e.g., Hernquist 1990; Naab & Trujillo 2006). At the same time, the central regions of elliptical galaxies display a dichotomy between “core” and “cusp” systems (Faber et al. 1997; Lauer et al. 2007), commonly interpreted as the result of stellar scouring by binary black holes in gas-poor mergers (Begelman, Blandford & Rees 1980; Milosavljević & Merritt 2001). In contrast, gas-rich systems are expected to regenerate central cusps through dissipative star formation (Hopkins et al. 2009).

Parallel to these developments, it has become increasingly clear that active galactic nucleus (AGN) feedback plays a central role in regulating galaxy evolution. In particular, radio-loud AGN produce relativistic jets that interact strongly with the surrounding interstellar and intracluster medium, heating gas, driving turbulence, and suppressing cooling flows (McNamara & Nulsen 2007; Fabian 2012). Observationally, radio-loud systems are often associated with massive ellipticals hosting low-Eddington accretion flows, while radiatively efficient, radio-quiet quasars are more commonly found in gas-rich environments (Best & Heckman 2012; Heckman & Best 2014). Despite this, the connection between AGN feedback, stellar kinematics, and global galaxy structure remains incompletely understood.

In this work, we propose a unified framework in which the diversity of galaxy properties arises from the interplay between black hole merger physics and subsequent jet-driven and accretion-driven feedback, with a central role played by the orientation of the accretion flow relative to the black hole spin. We assume that massive ellipticals originate from gas-rich mergers, but that the subsequent evolution bifurcates depending on whether the accretion flow is counterrotating or corotating with respect to the black hole. In the counterrotating case, which is expected to be comparatively rare, angular momentum extraction from the black hole binary can proceed efficiently through a circumbinary disk, reducing the need for strong coupling to the stellar component during coalescence. These systems enter a radiatively efficient FRII (Fanaroff-Riley II; Fanaroff & Riley 1974) high-excitation radio galaxy phase and subsequently evolve, as the black hole spin passes through zero and into corotation, into long-lived FRI (Fanaroff-Riley I; Fanaroff & Riley 1974) low-excitation radio galaxies.

We argue that this extended FRI phase is the dominant driver of the observable stellar properties of radio-loud ellipticals. As jets interact with the multiphase interstellar medium, they generate turbulence and bulk gas motions that can influence subsequent star formation. Stars forming in this dynamically disturbed environment inherit non-ordered kinematics, contributing to enhanced stellar velocity dispersions. At the same time, jet-driven heating suppresses central star formation, regulating the buildup of nuclear stellar density. The combined effect of dynamically hot stellar populations and suppressed central star formation drives the system toward high Sérsic index profiles through collisionless evolution.

In contrast, when the accretion flow is corotating, the system evolves as a radio-quiet quasar. In this case, black hole growth and stellar velocity dispersion increase in tandem, reflecting stronger coupling between the black hole and the stellar component. These systems are expected to follow a more tightly correlated evolutionary path, with continued gas inflow enabling dissipative star formation that can rebuild central stellar cusps.

Within this framework, the observed diversity of galaxy structure—including Sérsic index, velocity dispersion, star formation rate, and nuclear stellar density—arises naturally from the competition between these two evolutionary pathways. The $M_{\mathrm{BH}} - \sigma$ relation emerges as a secondary consequence, reflecting either coupled or decoupled growth depending on the evolutionary track. This picture makes clear, testable predictions for the relationship between jet activity, stellar kinematics, and structural parameters, providing a new avenue for understanding the co-evolution of galaxies and their central black holes.

In Section 2, we develop the radio-loud evolutionary pathway, focusing on systems in which counterrotating accretion leads to jet-dominated evolution and its impact on stellar structure and kinematics. In Section 3, we examine the contrasting radio-quiet pathway, in which corotating accretion results in a more tightly coupled evolution of black hole growth and stellar properties.

## 2. The Radio-Loud Evolutionary Pathway

We begin by considering systems formed through mergers of gas-rich galaxies, in which inflowing cold gas settles into a circumnuclear disk as the two central black holes inspiral toward coalescence. In the subset of systems where the circumbinary accretion flow is counterrotating with respect to the orbital angular momentum of the black hole binary (Figure 1, right), angular momentum extraction can be mediated efficiently by the circumbinary disk itself. In this configuration, the binary transfers angular momentum primarily to the surrounding gas rather than to the stellar component, allowing coalescence to proceed without requiring strong stellar dynamical coupling. As a result, the nuclear stellar distribution is largely preserved during the merger, and significant stellar scouring is avoided.

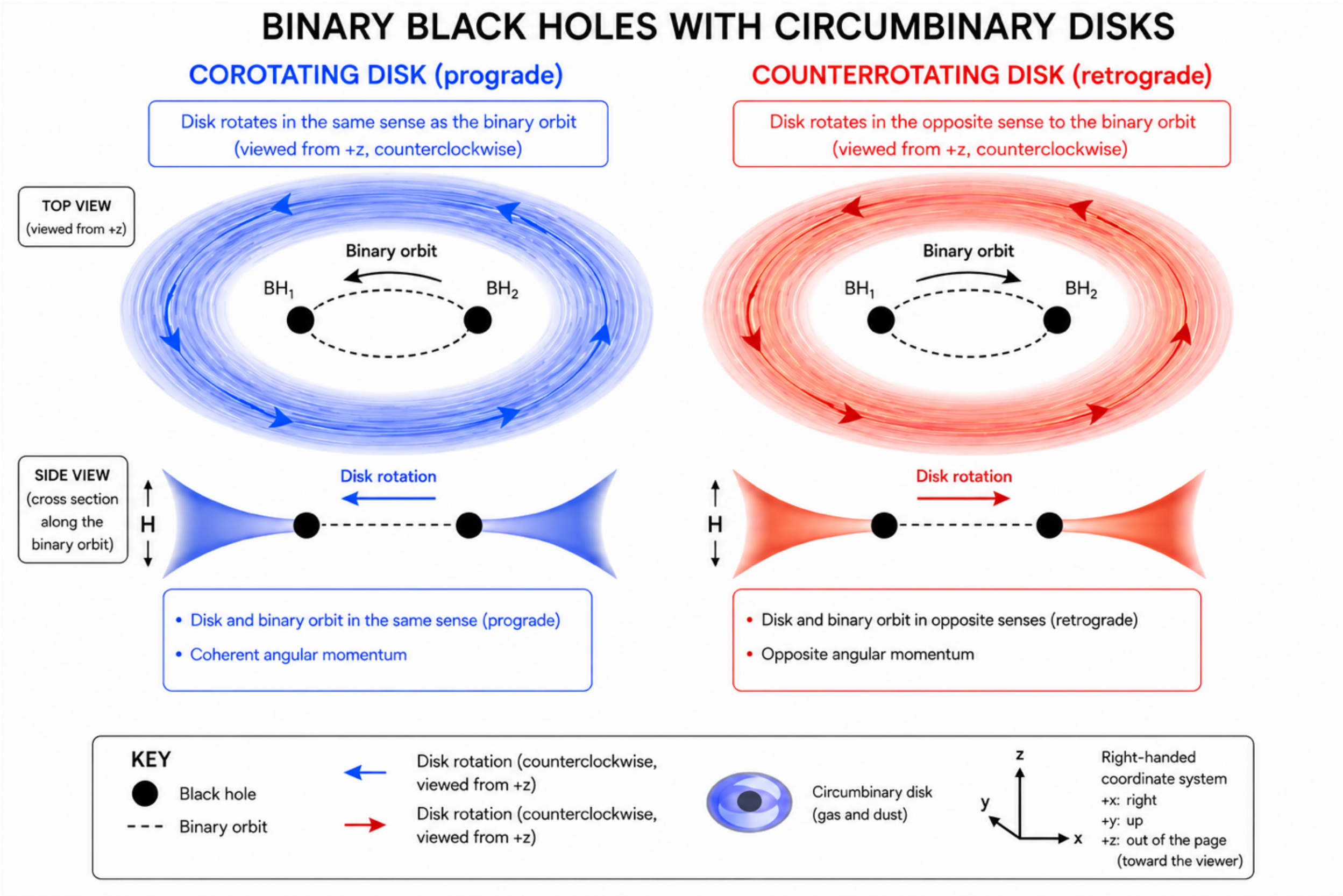

Figure 1: Schematic drawing of circumbinary disks around merging black holes. Left: Corotating circumbinary disk that leads to a radio quiet quasar. Right: Counterrotating circumbinary disk that leads to a radio loud quasar.

This counterrotating configuration, and its consequences for black hole evolution and jet production, underpins the framework developed by Garofalo, Evans & Sambruna (2010) and further expanded in Garofalo et al. (2023). In this picture, retrograde accretion onto the post-merger, rapidly spinning black hole drives powerful jet production, with feedback that remains dynamically significant over extended timescales. Because such counterrotating configurations require a specific black hole mass to disk mass ratio, they are expected to be comparatively rare among merger remnants. The quantitative estimate of post-merger counterrotation around a spinning black hole approaches 50% in massive cluster environments and drops below this value in less dense environments (Garofalo, North, Belga & Waddell 2020; King et al 2005). This explains the radio loud/radio quiet dichotomy.

Following coalescence, these systems are observed as FRII high-excitation radio galaxies, corresponding to a radiatively efficient phase with high accretion rates. During this stage, black hole mass increases rapidly, while the stellar velocity dispersion is only weakly affected. This reflects the relative weakness of disk winds in counterrotating accretion flows, where the larger innermost stable circular orbit (ISCO) reduces the efficiency of inner-disk radiation and limits coupling between the accretion flow and the surrounding gas.

Continued accretion drives the black hole spin toward zero, while the FRII jet deposits energy into the interstellar medium and gradually alters the accretion environment. As the system approaches zero spin, the accretion disk is no longer subject to the Bardeen–Petterson effect, allowing it to maintain the angular momentum of gas supplied from larger galactic scales. This can lead to a reorientation of the disk. As accretion proceeds, the black hole spins up in the prograde regime, producing a renewed jet that is misaligned with respect to the earlier FRII outflow. This newly formed, tilted jet can then directly impinge on the surrounding interstellar medium.

As accretion persists and the black hole spin evolves through zero into corotation, the system transitions into a renewed jet-dominated, low-Eddington state. Because of the tilt in the jet, its morphology is affected and the system becomes an FRI low-excitation radio galaxies. Because the accretion rate is low, the FRI phase can persist over extended timescales compared to the preceding HERG phase. Consequently, it plays a dominant role in shaping the long-term evolution of the host galaxy.

During this FRI phase, jets interact strongly with the surrounding multiphase interstellar medium, driving turbulence, shocks, and bulk gas motions that redistribute energy and momentum throughout the galaxy. Gas is heated and displaced, suppressing cooling and reducing the efficiency of star formation, particularly in the central regions (e.g., McNamara & Nulsen 2007; Fabian 2012). Stars forming within this dynamically disturbed gas inherit its kinematic properties, acquiring non-circular and randomized velocities. Over time, this process builds a stellar population with enhanced velocity dispersion.

Simultaneously, jet-driven heating suppresses star formation by preventing gas from cooling and condensing, especially in the central regions. This limits the formation of new stars in the nucleus and inhibits the development of a dense stellar cusp. As a result, the nuclear stellar density remains comparatively low relative to the outer regions of the galaxy. Because central star formation is suppressed, the stellar distribution is not replenished by newly formed stars, and the inner density profile evolves primarily through the gravitational redistribution of existing stars rather than through dissipative gas processes.

The suppression of central star formation, combined with the development of a dynamically hot stellar component, leads to a gradual reshaping of the stellar distribution. Because gas is prevented from cooling and forming stars in the nucleus, the inner regions are not replenished by dissipative inflow. At the same time, stars forming from jet-driven turbulent gas inherit elevated and non-ordered velocities, increasing the stellar velocity dispersion and broadening the distribution of stellar binding energies. In this collisionless regime, the evolution of the stellar profile is governed primarily by the redistribution of stellar orbits rather than by dissipative processes. The combined effect is a relative enhancement of the outer light profile and a suppression of central density growth, driving the system toward higher Sérsic index values over time. The radio-loud pathway naturally produces a two-stage evolution in the $M_{\mathrm{BH}} - \sigma$ plane. During the FRII HERG phase, black hole mass grows rapidly while the stellar velocity dispersion remains approximately constant, corresponding to vertical evolution in the plane. In contrast, during the extended FRI phase, the velocity dispersion increases because of jet-regulated star formation, while black hole mass evolves more slowly due to low accretion rates, leading to horizontal evolution. This sequence yields a characteristic trajectory in which black hole growth precedes the increase in stellar velocity dispersion, distinguishing radio-loud systems from their radio-quiet counterparts.

Quantitatively, jet energy E during the FRI phase is injected into the ISM over time

$$\frac{dE}{dt} \sim P_{\text{jet}}.$$

Assume energy goes into turbulence

$$\frac{1}{2} M_{\text{gas}} v_{\text{gas}}^2 \sim P_{\text{jet}} t$$

With $M_{\text{gas}}$ the mass of the gas and $v_{\text{gas}}$ its speed.

So

$$v_{\text{gas}} \sim \left(\frac{2P_{\text{jet}}t}{M_{\text{gas}}}\right)^{1/2}.$$

Since stars form from this gas, their velocity dispersion

$$\sigma \quad \sim v_{\text{gas}}$$

and we have

$$\sigma \quad \sim \left(\frac{2P_{\text{jet}}t}{M_{\text{gas}}}\right)^{1/2}$$

During this FRI phase, the accretion rate $\dot{M}_{\text{BH}}$ obeys

$$\dot{M}_{\text{BH}} \ll \dot{M}_{\text{HERG}}$$

with $\dot{M}_{\mathrm{HERG}}$ the accretion rate during the HERG phase

So

$$\frac{dM_{\mathrm{BH}}}{dt} \approx 0, \ \frac{d\sigma}{dt} > 0.$$

The evolution of the Sérsic index n in the radio-loud pathway can be understood in terms of the redistribution of stellar binding energies under jet-driven feedback. In collisionless systems, higher Sérsic indices correspond to broader distributions of stellar binding energies. During the FRI phase, jets inject energy into the interstellar medium with high coupling efficiency, driving turbulent gas motions that are inherited by newly formed stars. The resulting increase in stellar velocity dispersion implies a broadening of the stellar energy distribution, with

$$\Delta n \propto \sigma^2 \sim \left(\frac{\epsilon_{\mathrm{couple}} P_{\mathrm{jet}} t}{M_*}\right)$$

where $\epsilon_{\mathrm{couple}} \approx 1$ due to the tilted FRI jet. At the same time, jet-driven heating suppresses central star formation, preventing the buildup of a dense stellar cusp. The combination of energy injection and central suppression leads to a systematic increase in the Sérsic index over time. In contrast, during the FRII phase, the low coupling efficiency of the jet implies negligible impact on both the stellar energy distribution and the central density, leaving the Sérsic index largely unchanged.

## 3. The Radio-Quiet Evolutionary Pathway

In the majority of merger remnants, the accretion flow ends up corotating with respect to the orbital angular momentum of the black hole binary (Figure 1, left). In this configuration, angular momentum extraction through a circumbinary disk is less efficient (Nixon et al 2011), and the binary instead couples more strongly to the surrounding stellar component by way of gravitational torques. As a result, energy and angular momentum are transferred to stars in the nuclear region, leading to stellar heating and redistribution during the inspiral and coalescence phases.

Unlike the counterrotating case, where the stellar distribution is largely preserved, this pathway establishes an early dynamical connection between black hole evolution and the stellar component. Following coalescence, these systems are observed as radio-quiet quasars, corresponding to radiatively efficient accretion at high rates. In this regime, the accretion disk extends to small radii, enhancing radiative efficiency and enabling the production of powerful disk winds that suppress jets. Our argument relies only on standard accretion disk theory: a smaller ISCO increases the local dissipation rate and radiative efficiency of the disk, providing a larger reservoir of energy that can couple to the surrounding gas. We therefore expect a greater tendency toward disk-driven feedback in high-spin prograde systems, independent of the specific wind-launching mechanism. These winds interact with the surrounding interstellar medium and play a central role in shaping the kinematic and structural evolution of the host galaxy. Because disk-wind feedback operates contemporaneously with accretion, stellar velocity dispersion increases alongside black hole mass, leading to a coupled evolutionary pathway.

In the absence of strong, sustained jet feedback, the interstellar medium is able to cool efficiently and continue flowing toward the central regions. This ongoing gas supply fuels star formation, particularly in the nucleus, where dissipation allows gas to lose energy and settle into deeper regions of the potential well. The evolution of the nuclear stellar density can be expressed schematically as

$$\dot{\rho}_{\text{nuc}} \propto \dot{M}_{\text{cool}} - \dot{M}_{\text{wind}}$$

with the cooling and wind rates

$$\dot{M}_{\text{cool}}, \dot{M}_{\text{wind}}.$$

Because disk winds are momentum/energy-limited and anisotropic, they cannot completely offset the gravitationally driven inflow of cooling gas in massive, gas-rich systems. This implies

$$\dot{M}_{\text{cool}} \gtrsim \dot{M}_{\text{wind}}$$

so that

$$\dot{\rho}_{\text{nuc}} > 0$$

This leads to the buildup or maintenance of a dense stellar cusp in the central regions.

The increase in stellar velocity dispersion in radio-quiet systems is driven primarily by disk-wind feedback associated with radiatively efficient, prograde accretion. Because the accretion disk extends to smaller radii than in the counterrotating case, radiative output is enhanced, enabling the launch of powerful winds that couple efficiently to the surrounding gas. The momentum and energy injection from these winds can be approximated as

$$\dot{P}_{\text{wind}} \sim \frac{L}{c}, \quad \dot{E}_{\text{wind}} \sim \epsilon_{\text{w}} \dot{M} c^2$$

where $L$ is the radiative luminosity and $\epsilon_{\text{w}}$ is the wind efficiency. These winds drive bulk flows and turbulence in the interstellar medium, redistributing gas and inducing non-ordered motions.

Stars forming within this disturbed gas inherit its kinematic properties, acquiring elevated and randomized velocities. As a result, the stellar velocity dispersion increases contemporaneously with black hole growth.

The continued inflow of gas and central star formation leads to a structural evolution dominated by dissipative processes. Gas loses energy and migrates inward, forming stars that increase the central stellar density. This inward redistribution steepens the inner density profile and counteracts the broadening of the stellar energy distribution associated with collisionless evolution. As a result, the Sérsic index evolves under the competing influences of stellar heating and dissipative inflow. In contrast to the radio-loud pathway—where central suppression and collisionless processes drive $n$ upward—the presence of ongoing central star formation moderates the increase in $n$, and can maintain lower or intermediate Sérsic index values.

The radio-quiet pathway produces a coupled evolution in the $M_{\mathrm{BH}} - \sigma$ plane. Because both black hole mass growth and stellar velocity dispersion are driven by disk accretion and associated wind feedback, the system evolves along an approximately diagonal trajectory

$$\frac{d\sigma}{dt} \propto \frac{dM_{\mathrm{BH}}}{dt}.$$

This contrasts with the radio-loud pathway, where black hole growth precedes the increase in $\sigma$, resulting in a two-stage, non-linear trajectory.

The radio-quiet evolutionary pathway is characterized by corotating accretion and strong coupling between the black hole system and the surrounding gas, efficient disk-wind feedback during radiatively efficient accretion, simultaneous growth of black hole mass and stellar velocity dispersion, continued gas inflow and central star formation, increasing nuclear stellar density and maintenance of cuspy profiles, structural evolution dominated by dissipative processes, and diagonal evolutionary track in the $M_{\mathrm{BH}} - \sigma$ plane.

## 4. Quantitative Implications for the $M_{\mathrm{BH}} - \sigma$ Relation

As a result of post-merger cold-gas accretion onto a rotating black hole in both evolutionary pathways, the initial differences between radio-loud and radio-quiet systems arise from differences in the efficiency with which accretion-powered feedback couples to the surrounding gas. We assume that the increase in stellar velocity dispersion during the radiatively efficient phase scales with the radiative efficiency of the accretion flow, $\eta$, and the amount of black-hole growth, $\Delta_{\mathrm{MBH}}$,

$$\Delta\sigma_{\mathrm{HERG}} \propto \eta \, \Delta_{\mathrm{MBH}}.$$

Because rapidly spinning prograde accretion disks are more efficient than rapidly spinning retrograde disks, radio-quiet quasars experience a larger increase in stellar velocity dispersion for a given increase in black-hole mass. Consequently,

$$\Delta\sigma_{RQQ} / \Delta\sigma_{HERG} = \eta_{pro} / \eta_{retro}.$$

For representative values associated with rapidly spinning black holes, $\eta_{pro} \approx 0.3$ and $\eta_{retro} \approx 0.05$, implying

$$\Delta\sigma_{RQQ} / \Delta\sigma_{HERG} \approx 6.$$

Thus, for the same amount of black-hole growth, radio-quiet quasars increase their stellar velocity dispersions approximately six times more efficiently than radio-loud quasars during the radiatively efficient phase.

If the retrograde HERG phase produces an increase $\Delta\sigma_{HERG}$, then the corresponding increase in a radio-quiet quasar is expected to be approximately $6\Delta\sigma_{HERG}$. The two populations therefore emerge from the HERG phase experienced by the radio loud quasar with systematically different velocity dispersions.

The subsequent evolution of radio-loud systems differs fundamentally from that of radio-quiet quasars. Once the accretion flow transitions from a radiatively efficient thin disk to an ADAF, disk winds are strongly suppressed and black-hole growth becomes negligible. The dominant source of subsequent evolution is the tilted FRI jet, which continues to inject energy into the multiphase interstellar medium and increase the stellar velocity dispersion. The total velocity dispersion of an evolved radio-loud system is therefore

$$\sigma_{RL} = \sigma_0 + \Delta\sigma_{HERG} + \Delta\sigma_{FRI},$$

where $\sigma_0$ is the velocity dispersion established by the merger remnant, $\Delta\sigma_{HERG}$ is the wind-driven contribution acquired during the retrograde HERG phase, and $\Delta\sigma_{FRI}$ is the jet-driven contribution acquired during the prolonged FRI phase.

In contrast, the final velocity dispersion of a radio-quiet system is

$$\sigma_{RQQ} = \sigma_0 + \Delta\sigma_{RQQ}.$$

The radio-loud evolutionary pathway therefore consists of two distinct stages, an initial thin-disk phase in which black-hole growth and velocity-dispersion growth occur simultaneously although less so for velocity dispersion compared to radio quiet quasars, followed by a prolonged ADAF-driven FRI phase in which stellar velocity dispersion continues to increase while black-hole growth largely stalls. The effective evolutionary slope in the $M_{BH} - \sigma$ plane is consequently reduced relative to that of radio-quiet quasars,

$$S_{RL} < S_{RQQ}.$$

As the FRI phase persists, radio-loud systems migrate toward larger stellar velocity dispersions at nearly fixed black-hole mass. Mature FRI radio galaxies are therefore expected to occupy a shallower locus in the $M_{BH} - \sigma$ plane and to lie systematically below the radio-quiet sequence. The observed scatter and apparent bifurcation in the $M_{BH} - \sigma$ relation arise naturally from the coexistence of these two evolutionary pathways.

## 5. Discussion and Conclusions

We have presented a unified framework for the evolution of massive elliptical galaxies in which the structural and kinematic properties of the stellar component—specifically the Sérsic index, stellar velocity dispersion, star formation rate, and nuclear stellar density—are determined by the interplay between accretion geometry and feedback mechanisms. Central to this picture is a bifurcation between counterrotating and corotating accretion flows following gas-rich mergers, which leads to distinct evolutionary pathways corresponding to radio-loud and radio-quiet systems.

In the radio-loud pathway, counterrotating accretion enables angular momentum extraction from the black hole binary through a circumbinary disk, thereby avoiding strong coupling to the stellar component during coalescence. The system subsequently evolves through a radiatively efficient FRII phase into a long-lived FRI phase as the black hole spin transitions through zero and into corotation. It is during this prolonged FRI phase that the dominant impact on the host galaxy occurs. The tilted FRI jet couples efficiently to the multiphase interstellar medium, driving turbulence and bulk gas motions that are inherited by newly formed stars, leading to enhanced stellar velocity dispersions. At the same time, jet-driven heating suppresses cooling and star formation, particularly in the central regions, preventing the buildup of a dense stellar cusp. The combination of dynamically hot stellar populations and suppressed central star formation leads to collisionless evolution toward higher Sérsic index profiles. In this scenario, black hole growth precedes the increase in stellar velocity dispersion, producing a characteristic two-stage trajectory in the $M_{\mathrm{BH}} - \sigma$ plane.

In contrast, the radio-quiet pathway is characterized by corotating accretion and efficient disk-wind feedback. In these systems, angular momentum extraction during the merger phase couples more strongly to the stellar component, and the subsequent radiatively efficient accretion phase produces powerful winds that redistribute gas throughout the galaxy. Unlike jets, these winds are able to act contemporaneously with black hole growth, driving turbulence and bulk motions in the interstellar medium while still allowing a substantial fraction of gas to cool and flow inward. As a result, stellar velocity dispersion increases in tandem with black hole mass, and continued dissipative inflow fuels central star formation, maintaining or rebuilding a dense stellar cusp. The structural evolution is therefore governed by a balance between stellar heating and dissipative inflow, leading to more moderate Sérsic index evolution and a tightly correlated, approximately diagonal track in the $M_{\mathrm{BH}} - \sigma$ plane.

A key implication of this framework is that the $M_{\mathrm{BH}} - \sigma$ relation is not a fundamental constraint imposed at a single epoch, but rather the emergent outcome of distinct evolutionary pathways. Powerful radio-loud systems follow a two-stage evolution, first increasing black hole mass at approximately fixed stellar velocity dispersion, and later increasing $\sigma$ during the FRI phase. Radio-quiet systems, by contrast, evolve along a coupled trajectory in which both quantities grow simultaneously. The observed scatter in the $M_{\mathrm{BH}} - \sigma$ relation may therefore reflect the relative contribution of these two pathways.

The model also makes clear predictions for the structural properties of galaxies. Evolved radio-loud systems should preferentially exhibit higher Sérsic indices and lower nuclear stellar densities, reflecting the suppression of central star formation and the dominance of collisionless evolution. Radio-quiet systems should show higher central densities and a broader range of Sérsic indices, shaped by ongoing dissipative processes. In addition, the origin of stellar velocity dispersion differs fundamentally between the two cases: in radio-loud systems it arises primarily from jet-driven gas dynamics during the FRI phase, whereas in radio-quiet systems it is driven by disk-wind feedback operating during the quasar phase.

Several observational tests can be used to evaluate this framework. First, one may search for correlations between jet morphology, orientation, and stellar velocity dispersion, particularly in systems transitioning between FRII and FRI states. Second, measurements of nuclear stellar density profiles in radio-loud and radio-quiet systems can test the predicted suppression or regeneration of central cusps. Third, the distribution of galaxies in the $M_{\mathrm{BH}} - \sigma$ plane can be examined for evidence of bifurcated evolutionary tracks. Finally, comparisons of star formation rates and gas content across AGN classes can directly probe the role of jet and wind feedback in regulating cooling.

We emphasize that the framework presented here does not rely on invoking subsequent dry mergers to explain the structural evolution of massive ellipticals. Instead, it attributes the origin of key galaxy properties to the combined effects of black hole merger dynamics, accretion geometry, and feedback-driven interaction with the interstellar medium. In this sense, galaxy structure is not set solely at the time of the merger, but continues to evolve over extended periods, particularly during the jet-dominated phase in radio-loud systems. We also point out that in this work we have specifically singled out environments where our model prescribes dominant AGN feedback but have already explored weaker and different kinds of feedback in less dense merger environments as well as in spiral galaxies where triggering is due to secular processes.

In summary, we have shown that a unified treatment of accretion geometry and feedback provides a natural explanation for the diversity of structural and kinematic properties observed in massive elliptical galaxies. In this framework, the central black hole plays a primary dynamical role, with its spin and accretion orientation determining the mode of feedback and, consequently, the evolution of the stellar component. Jet- and wind-driven feedback imprint themselves on stellar kinematics, star formation, and global structure, implying that the properties of massive ellipticals are not merely correlated with black hole growth, but are fundamentally shaped by it. This picture elevates the black hole from a more passive participant in galaxy evolution to the principal driver of its long-term structural and dynamical state.

## Acknowledgment

D.G. thanks the anonymous referee for insightful comments that helped improve the manuscript, particularly by motivating a more quantitative treatment of the M-sigma relation.

## Data Availability

The data are included in the manuscript

## References

Begelman, M. C., Blandford, R. D., & Rees, M. J. 1980, Nature, 287, 307

Best, P. N., & Heckman, T. M. 2012, MNRAS, 421, 1569

Blandford, R. D., & Payne, D. G. 1982, MNRAS, 199, 883

Blandford, R. D., & Znajek, R. L. 1977, MNRAS, 179, 433

Ciotti, L. 1991, A&A, 249, 99

Fabian, A. C. 2012, ARA&A, 50, 455

Fanaroff, B. L., & Riley, J. M. 1974**,** MNRAS, 167**,** 31P–36P.

Faber, S. M., Tremaine, S., Ajhar, E. A., et al. 1997, AJ, 114, 1771

Faucher-Giguère, C.-A., & Quataert, E. 2012, MNRAS, 425, 605

Ferrarese, L., & Merritt, D. 2000, ApJL, 539, L9

Garofalo, D., Christian, D. J., et al. 2023, Open Journal of Astrophysics, 6, 37

Garofalo, D., North, M., Belga, L., Waddell, K. 2020, ApJ, 890, 144

Garofalo, D., Evans, D. A., & Sambruna, R. M. 2010, MNRAS, 406, 975

Gebhardt, K., Bender, R., Bower, G., et al. 2000, ApJL, 539, L13

Graham, A. W., & Driver, S. P. 2005, PASA, 22, 118

Heckman, T. M., & Best, P. N. 2014, ARA&A, 52, 589

Hernquist, L. 1990, ApJ, 356, 359

Hjorth, J., & Madsen, J. 1995, ApJ, 445, 55

Hopkins, P. F., Cox, T. J., Younger, J. D., & Hernquist, L. 2009, ApJS, 181, 135

King, A. 2003, ApJL, 596, L27

King, A. 2005, ApJL, 635, L121

King, A.R. et al 2005, MNRAS, 363, 49

Kormendy, J., & Ho, L. C. 2013, ARA&A, 51, 511

Lauer, T. R., Faber, S. M., Richstone, D., et al. 2007, ApJ, 664, 226

McNamara, B. R., & Nulsen, P. E. J. 2007, ARA&A, 45, 117

Milosavljević, M., & Merritt, D. 2001, ApJ, 563, 34

Naab, T., & Trujillo, I. 2006, MNRAS, 369, 625

Nixon, C.J., Cossins, P.J., King, A.R. & Pringle, J.E., 2011, MNRAS, 412, 1591

Reeves, J. N., O’Brien, P. T., & Ward, M. J. 2003, ApJL, 593, L65

Sérsic, J. L. 1968, Atlas de Galaxias Australes (Córdoba: Obs. Astron.)

Tombesi, F., Cappi, M., Reeves, J. N., et al. 2010, A&A, 521, A57